\documentclass[11pt,letterpaper]{article}
\usepackage[margin=1in]{geometry}
\usepackage{amsmath,amssymb,amsthm,bm,graphicx,booktabs,microtype,caption}
\usepackage[round,authoryear]{natbib}
\usepackage{xcolor}
\usepackage[colorlinks=true,linkcolor=black,citecolor=blue!55!black,urlcolor=blue!55!black]{hyperref}
\hypersetup{pdftitle={Advective balance in axisymmetric vortex rings: globally matched equilibria and the onset of viscous evolution},pdfauthor={Ruo-Qian Wang},pdfsubject={Axisymmetric vortex dynamics},pdfkeywords={vortex rings, advective balance, viscous diffusion}}
\usepackage{fancyhdr}
\usepackage{placeins}
\allowdisplaybreaks[2]

\newtheorem{proposition}{Proposition}
\newcommand{\DD}{\mathcal{D}}
\newcommand{\Dstar}{\Delta^*}
\newcommand{\avg}[1]{\left\langle #1\right\rangle_c}
\title{Advective balance in axisymmetric vortex rings: globally matched equilibria and the onset of viscous evolution}
\author{Ruo-Qian Wang}
\date{}
\begin{document}
\maketitle
\begin{abstract}
The reduced vorticity of a steadily translating, swirl-free axisymmetric Euler vortex can be prescribed as a function of the Stokes streamfunction through exact cancellation of nonlinear transport. We develop a global representation of this equilibrium problem using the five-dimensional Newtonian potential and a Gegenbauer spectral expansion, allowing the rotational core, exterior potential flow and translation speed to be determined simultaneously. Two equilibria with linear and quadratic reduced-vorticity functions reproduce the radial asymmetry of a post-formation vortex ring, although their cross-sectional areas are underestimated relative to a direct numerical simulation benchmark. The quadratic closure reduces the peak-normalized radial vorticity error from 3.10\% for a Fourier--Whittaker reference solution to 2.26\%. We then derive an instantaneous viscous compatibility condition that accounts for both the evolving streamfunction and propagation speed. For axis-touching bubbles with a nonzero one-sided slope of the vorticity function at the dividing streamline, we prove that exact advective balance cannot persist under viscosity, irrespective of the initial acceleration of the translating frame. A multiple-time-scale analysis yields a conservative diffusion law in enclosed-volume coordinates and a periodic correction to the leading-order vorticity--streamfunction relation. At the initially sharp edge of the inviscid equilibrium, a local diffusion analysis predicts the emergence of nonzero reduced vorticity on the dividing streamline, proportional to the square root of diffusive time. Short-time axisymmetric Navier--Stokes computations quantify the initial response of the interior and the departure from the instantaneous streamline-averaged tendency. The analysis distinguishes the exact inviscid balance, its viscous obstruction and the regime in which an averaged description is admissible.
\end{abstract}

\section{Introduction}
Vortex rings constitute a fundamental class of coherent structures in incompressible fluid flows. Their translation and internal circulation depend on the distribution of azimuthal vorticity as well as on the geometry of the vorticity support. Classical inviscid models, including Hill's spherical vortex \citep{hill1894} and the Norbury--Fraenkel family \citep{norbury1973}, provide important equilibrium descriptions, but their assumption of reduced vorticity uniform within the rotational region does not reproduce the continuous, peaked vorticity profiles of post-formation laminar rings. Viscous models derived from the diffusion equation offer smooth vorticity distributions \citep{fukumoto2008,kaplanski2012}, whereas the neglect of nonlinear transport restricts their ability to reproduce the strain-induced deformation of the core. Higher-order asymptotic methods account for these effects in thin rings \citep{fukumoto2000,gallay2024}. The accurate description of finite-thickness rings remains of particular interest, since the geometric and vorticity characteristics need not be determined by a single core-thickness parameter.

An earlier analytical model \citep{wang2016} exploited a special property of the steady axisymmetric vorticity equation: the advective terms cancel if reduced vorticity is prescribed as a function of the streamfunction. A linear vorticity function reduces the Euler equations to a form of the Grad--Shafranov equation for which a Fourier--Whittaker representation is available, building on the equilibrium solutions of \citet{atanasiu2004}. A Rayleigh spectral weighting yields a family of vortex structures whose radial vorticity profiles compare favorably with DNS \citep{danaila2008}. However, the spectral weighting is not determined by the condition that the vortex translate in an otherwise quiescent, unbounded fluid. In particular, the interior solution and the exterior irrotational flow must jointly determine the dividing streamline and translation speed.

The general inviscid free-boundary problem has been treated by several authors. \citet{zhang2013} studied elliptically bounded vortices; \citet{danaila2015} formulated an inverse problem for identifying the vorticity function from flow observations. The five-dimensional reformulation has also been used in existence theory for smooth vortex rings near the Hill--Norbury family \citep{radu2026}. These studies establish the mathematical setting for the globally matched equilibrium calculations developed below.

A closely related question is whether the same nonlinear transport balance can provide a basis for viscous ring models. \citet{shariff2018} observed approximate advective balance in DNS and proposed in their concluding section that diffusion be combined with averaging on closed streamlines. They also identified the nonzero vorticity-function intercept near the dividing streamline and the importance of edge-layer leakage. Their proposed averaged diffusion equation is a direct antecedent of the viscous reduction considered here. Here the moving streamfunction contours are retained explicitly, and a necessary condition for the persistence of exact balance is obtained. An enclosed-volume formulation then gives the conservative diffusion operator and the first-order correction required by streamline periodicity. These developments are consistent with the classical closed-streamline solvability argument of \citet{batchelor1956} and the role of streamline mixing discussed by \citet{rhines1983}.

The analysis proceeds from the global inviscid free-boundary problem to the initial viscous response of its equilibria. The first objective is to determine whether exact balance is preserved under diffusion when the translating frame is allowed to accelerate. The second is to identify the conservative interior evolution and the local edge-layer mechanism that replace exact balance. The analytical results are examined using two computed Euler equilibria, a post-formation DNS benchmark and short-time Navier--Stokes calculations.

\section{Governing equations and exact nonlinear balance}
Consider an incompressible fluid in $\mathbb{R}^3$, with density taken as unity, kinematic viscosity $\nu$, and axisymmetric velocity without swirl. Let $r$ be cylindrical radius and $x=z-Z(t)$ the axial coordinate in a translating frame, where $U(t)=\dot Z(t)$. The Stokes streamfunction $\psi$ is defined using the conventional orientation
\begin{equation}
 u_r=-\frac{1}{r}\psi_x,\qquad u_x=\frac{1}{r}\psi_r,
 \qquad \omega_\theta=\partial_xu_r-\partial_ru_x.
 \label{eq:velocity}
\end{equation}
Here $u_x$ is measured relative to the translating frame. The streamfunction in the laboratory frame is $\psi_{\mathrm{lab}}=\psi+Ur^2/2$. The gauge is fixed by $\psi(0,x)=0$. These definitions give
\begin{equation}
 q=\frac{\omega_\theta}{r},\quad
 \Dstar\psi=-r^2 q,\quad
 \Dstar=\partial_{rr}-r^{-1}\partial_r+\partial_{xx}.
 \label{eq:poisson}
\end{equation}
The sign convention in \eqref{eq:velocity} is used throughout and is chosen so that positive vorticity corresponds to positive streamfunction in the recirculating region of the examples considered below.

Using a fixed length scale $L$ and speed scale $U_*$, the nondimensional vorticity equation in the translating frame becomes
\begin{equation}
 q_t+\frac{1}{r}J(\psi,q)=\epsilon\DD q,
 \quad \epsilon=Re^{-1}=\frac{\nu}{U_*L},\quad
 \DD=\partial_{rr}+\frac{3}{r}\partial_r+\partial_{xx},
 \label{eq:transport}
\end{equation}
where $J(a,b)=a_r b_x-a_x b_r$. The same equation holds in an accelerating translating frame since the spatially uniform acceleration has zero curl. All subsequent variables are nondimensional unless stated otherwise.

For inviscid steady translation, \eqref{eq:transport} requires $J(\psi,q)=0$. On a region of connected regular streamlines, $q=f(\psi)$ satisfies this equation for any differentiable $f$, because $J(\psi,f(\psi))=f'(\psi)J(\psi,\psi)=0$. This is an exact cancellation of nonlinear advection, not an approximation obtained by discarding convection. The remaining equation is
\begin{equation}
 \Dstar\psi=-r^2 f(\psi).
 \label{eq:gs}
\end{equation}
The inviscid reduction is generally nonlinear. A linear choice of $f$ makes \eqref{eq:gs} linear within the rotational region but does not linearize the global free-boundary problem.

\section{Analytical representation and global matching}
\subsection{Vorticity closure and the free boundary}
We consider the illustrative vorticity law
\begin{equation}
 q=A S_\gamma(\psi),\qquad
 S_\gamma(\psi)=\psi_++\gamma\psi_+^2,
 \qquad \psi_+=\max(\psi,0),
 \label{eq:law}
\end{equation}
with $A>0$ and $\gamma\geq0$. The vortex is embedded in otherwise irrotational fluid. The rotational region is the positive-streamfunction component containing the vorticity maximum, and the dividing streamline is $\psi=0$ for $r>0$. The unknown boundary, rather than being prescribed, follows from the solution. At the axis $\psi=O(r^2)$, and the far-field condition is
\begin{equation}
 \psi\sim-\tfrac12 Ur^2\quad\text{as }s=(r^2+x^2)^{1/2}\to\infty.
 \label{eq:farfield}
\end{equation}
A positive threshold $\kappa$ may be introduced by replacing $\psi_+$ by $(\psi-\kappa)_+$ to obtain a vorticity support detached from the symmetry axis; that more general topology is not computed here. The zero-threshold examples have a ring-shaped vorticity maximum inside an axis-touching recirculating bubble. Their vorticity is continuous, but its gradient need not be continuous at the dividing streamline.

\subsection{Five-dimensional potential formulation}
Set $\psi=r^2 w$. Direct substitution yields
\begin{equation}
 \Dstar(r^2w)=r^2\DD w,\qquad \DD w=-q.
 \label{eq:lift}
\end{equation}
The operator $\DD$ is the five-dimensional Laplacian acting on a function invariant under rotations of four coordinates, with $r=|\bm{y}|$ for $\bm{y}\in\mathbb{R}^4$. In $\bm{X}=(\bm{y},x)\in\mathbb{R}^5$, the fundamental solution of $-\Delta_5$ is $(8\pi^2|\bm X|^3)^{-1}$. Consequently, for a localized source and a regular solution,
\begin{equation}
 \boxed{w(\bm{X})=-\frac{U}{2}+\frac{A}{8\pi^2}
 \int_{\mathbb{R}^5}\frac{S_\gamma(r_Y^2 w(\bm{Y}))}{|\bm{X}-\bm{Y}|^3}\,d^5\bm{Y}.}
 \label{eq:green}
\end{equation}
Equation \eqref{eq:green} is an exact nonlinear integral representation. It includes the exterior harmonic field and the far-field translation condition. For a sufficiently regular solution of the integral equation, $\psi$ and its first derivatives are continuous across the unknown interface, with no additional vortex sheet. This contrasts with truncating an interior solution on its first zero contour without matching its velocity to an exterior solution.

As a limiting analytical benchmark, the discontinuous closure $q=10H(\psi)$ admits the normalized Hill solution
\begin{equation}
 \psi_H=r^2\begin{cases}
 1-s^2,&s\leq1,\\[2pt]
 \tfrac23(s^{-3}-1),&s>1.
 \end{cases}
 \label{eq:hill}
\end{equation}
Both $\psi_H$ and its normal derivative match at $s=1$ and $U=4/3$. Equation \eqref{eq:hill} verifies the scaling, orientation and exterior matching independently of the numerical scheme. It is not the $\gamma=0$ member of \eqref{eq:law}, which instead has continuously vanishing vorticity at the edge.

\subsection{Gegenbauer spectral reduction}
For a vortex symmetric about $x=0$, write $\mu=x/s$ and expand the source in even Gegenbauer polynomials $G_\ell(\mu)=C_\ell^{(3/2)}(\mu)$:
\begin{equation}
 S_\gamma(\psi)=\sum_{\ell=0,2,4,\ldots}S_\ell(s)G_\ell(\mu),\qquad
 S_\ell=\frac{\int_{-1}^1 S_\gamma(\psi)G_\ell(\mu)(1-\mu^2)\,d\mu}{\int_{-1}^1G_\ell^2(\mu)(1-\mu^2)\,d\mu}.
\end{equation}
Writing $w=-U/2+\sum_\ell w_\ell G_\ell$, the radial equation is
\begin{equation}
 w_\ell''+\frac4s w_\ell'-\frac{\ell(\ell+3)}{s^2}w_\ell=-AS_\ell(s).
\end{equation}
The regular and decaying homogeneous solutions are $s^\ell$ and $s^{-\ell-3}$, respectively. Variation of parameters gives
\begin{equation}
 w_\ell(s)=\frac{A}{2\ell+3}\left[
 s^{-\ell-3}\int_0^s t^{\ell+4}S_\ell(t)\,dt
 +s^\ell\int_s^\infty t^{1-\ell}S_\ell(t)\,dt\right].
 \label{eq:radial}
\end{equation}
This representation makes the far-field condition transparent: outside the compact source, each mode decays as $s^{-\ell-3}$. The unknown coefficients are determined by the nonlinear source rather than by a prescribed Fourier modulus. The quadratures are exact at the continuum level, but the fixed point and angular expansion are evaluated numerically in this study.

\section{Computation and inviscid comparison}
\subsection{Numerical method and verification}
To remove amplitude and length scaling degeneracies, the equatorial radius of the zero-streamfunction bubble is set to unity and $\max\psi=1$. Given an iterate $\psi^{(k)}$, let $W^{(k)}$ denote the five-dimensional potential of $S_\gamma(\psi^{(k)})$ with the factor $A$ omitted. A normalized fixed-point update is
\begin{align}
 B^{(k)}(r,x)&=r^2[W^{(k)}(r,x)-W^{(k)}(1,0)],\\
 A^{(k+1)}&=1/\max B^{(k)},\\
 \widehat\psi^{(k+1)}&=A^{(k+1)}B^{(k)},\qquad
 U^{(k+1)}=2A^{(k+1)}W^{(k)}(1,0).
\end{align}
A relaxation factor of 0.4 is applied to the streamfunction. Iteration starts from a normalized Hill-type interior profile, extended as a negative function outside the sphere. The radial quadratures use the trapezoidal rule on $0\leq s\leq2$, beyond the compact vorticity support; the decaying multipoles extend the potential analytically outside this interval. The angular projection uses Gauss--Jacobi quadrature with weight $1-\mu^2$. The refined calculation employs 1201 radial nodes, 101 angular nodes and 31 even modes ($\ell\leq60$). A coarser calculation uses 601 radial nodes, 81 angular nodes and 25 even modes. The relative maximum update falls below $10^{-10}$ on the coarse grid for both closures. The numerical results establish convergence of these iterations to the reported discrete solutions, not a general existence or uniqueness theorem.

\begin{table}[!htbp]
\centering\small
\caption{Computed Euler equilibria. The coarse and refined values of $A$ and $U$ are compared using the same two normalizations. $r_p$ denotes the refined peak-vorticity radius.}
\label{tab:params}
\begin{tabular}{lrrrrr}
\toprule
$\gamma$ & $A$ (coarse) & $A$ (refined) & $U$ (coarse) & $U$ (refined) & $r_p$\\
\midrule
0 & 68.92856 & 68.92991 & 3.45083 & 3.45081 & 0.7686\\
0.15 & 62.79817 & 62.79940 & 3.37418 & 3.37426 & 0.7634\\
\bottomrule
\end{tabular}
\end{table}

Table \ref{tab:params} indicates that the normalization constants are insensitive to this refinement. An independent second-order finite-difference evaluation of $\Dstar\psi+r^2q$ on a meridional mesh ($\Delta r=\Delta x=0.004$) yields a relative interior discrete $L_2$ residual of about $5.3\times10^{-4}$ for the quadratic solution, restricted to $\psi>0.02$ and $r>0.03$. This tests the field equation away from the interface; it is not a global error bound or a convergence proof for the boundary derivatives.

\begin{figure}[!htbp]
\centering\includegraphics[width=\linewidth]{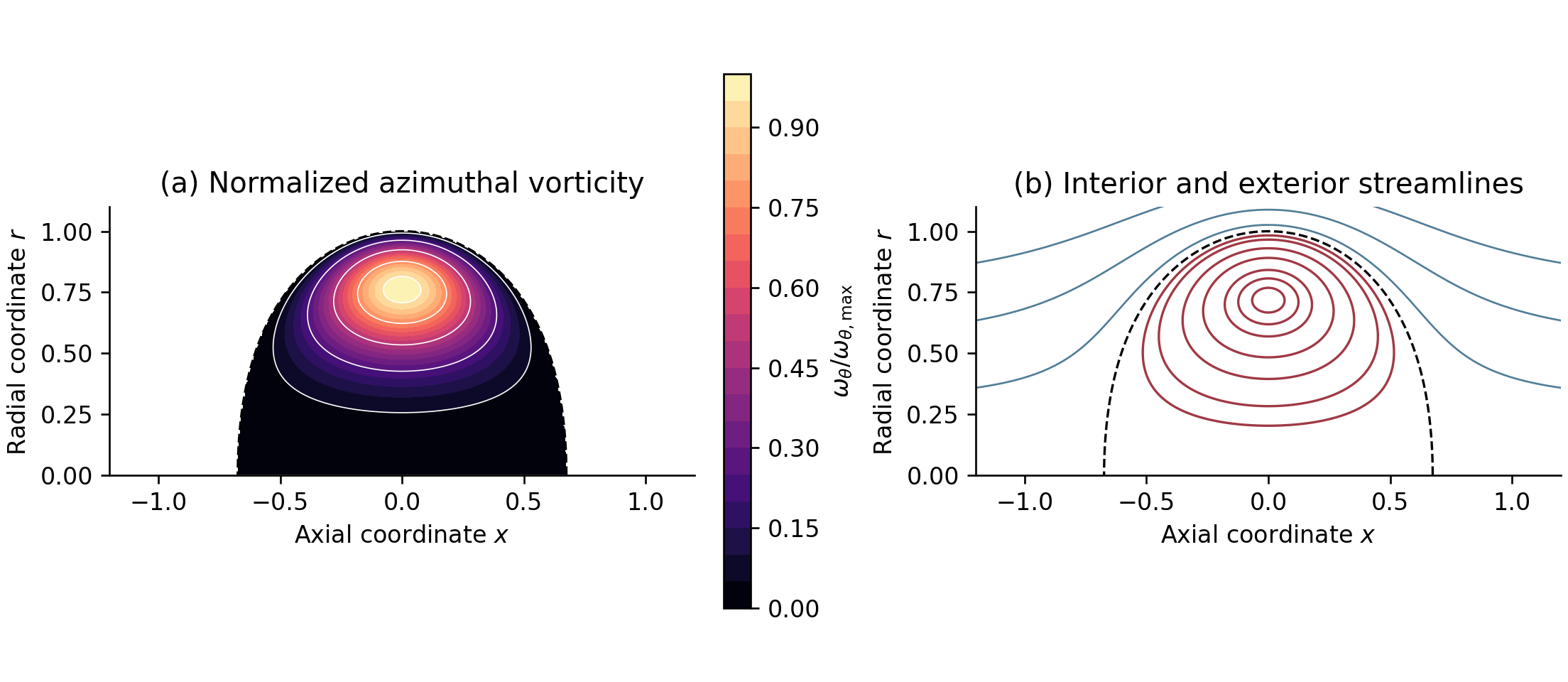}
\caption{Globally matched inviscid vortex for $\gamma=0.15$. The dashed curve is the dividing streamline. Vorticity decreases continuously to zero at the edge; streamlines outside the bubble are computed from the same global potential as the interior.}
\label{fig:fields}
\end{figure}

The calculated structure (figure \ref{fig:fields}) exhibits a pronounced vorticity maximum displaced from the symmetry axis, and nested, noncircular contours. The global representation avoids a discontinuity in velocity or an imposed elliptical bubble. Unlike the empirical spectral parameter of the original model, $\gamma$ directly specifies the nonlinear dependence of reduced vorticity on streamfunction.

\subsection{Comparison with the DNS benchmark}
For comparison we use the results of \citet{danaila2008} reproduced in figures 9 and 10 of \citet{wang2016}, corresponding to the post-formation ring at $tU_0/D=30$, $L/D=4$ and reported $Re=1400$. The comparison data are vector curves extracted from the earlier preprint PDF, rather than the original DNS arrays. Each radial vorticity curve is normalized by its own maximum and the radius of that maximum. The RMSE is computed on 701 equally spaced points over the DNS curve's normalized radial extent, $0\leq r/r_p\leq1.3855$, with linear interpolation. Values beyond the model support are set to zero. The coefficient $\gamma=0.15$ was selected during comparison with this profile; the resulting error measures goodness of fit rather than independent predictive accuracy. The original Whittaker curve and Hill's vortex provide reference models.

\begin{figure}[!htbp]
\centering\includegraphics[width=0.93\linewidth]{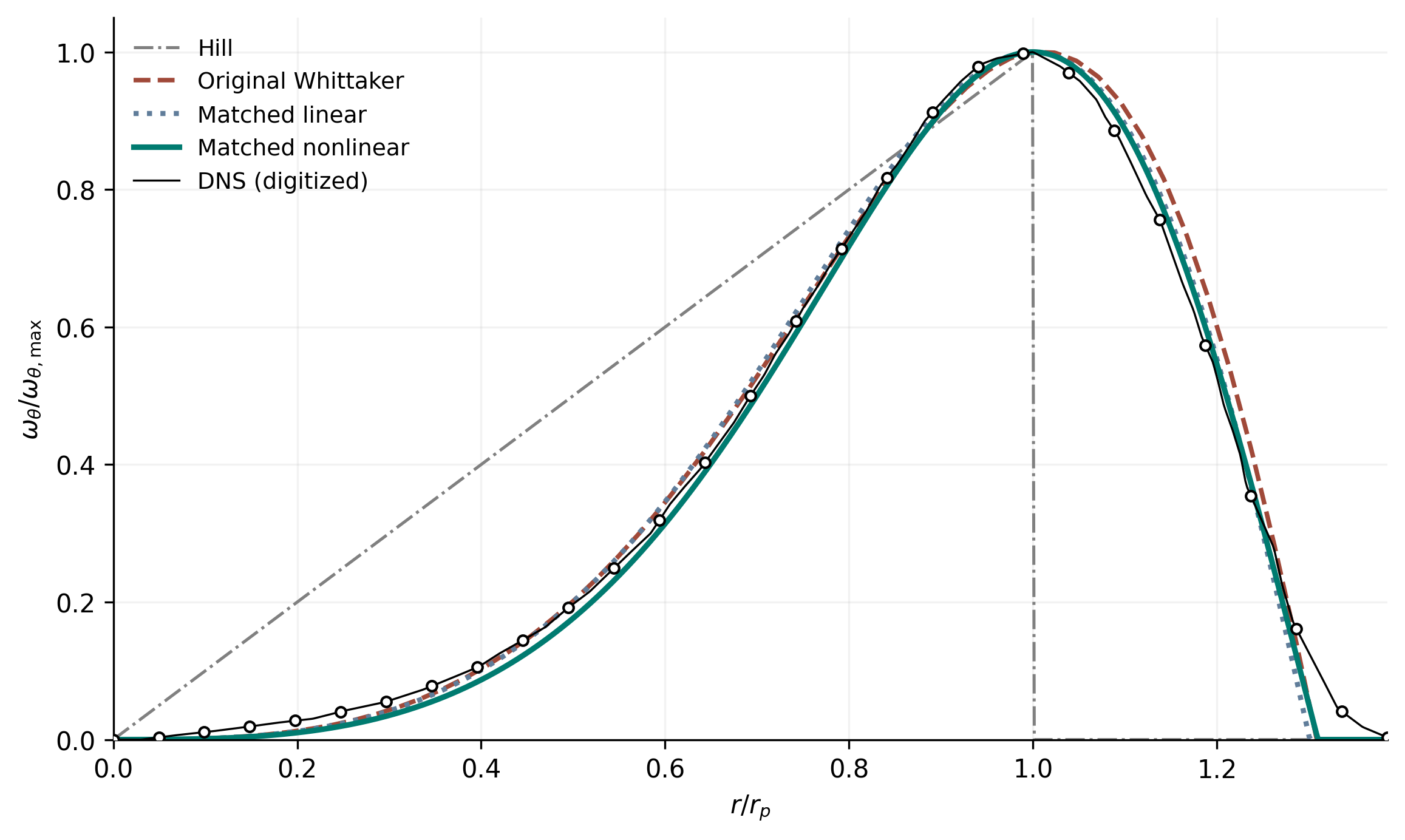}
\caption{Peak-normalized radial vorticity across the vortex midplane, compared with the digitized DNS benchmark. Markers on the DNS curve indicate subsamples of the interpolated digitized profile, not independently available simulation grid points.}
\label{fig:profile}
\end{figure}

\begin{table}[!htbp]
\centering\small
\caption{Peak-normalized radial vorticity RMSE, expressed as percentage of the normalized peak. The benchmark is digitized from the preprint curves; the nonlinear parameter is calibrated to this comparison.}
\label{tab:rmse}
\begin{tabular}{lr}
\toprule
Model & RMSE (\%)\\
\midrule
Hill vortex & 37.00\\
Original Whittaker model & 3.10\\
Globally matched linear closure & 2.51\\
Globally matched quadratic closure & 2.26\\
\bottomrule
\end{tabular}
\end{table}

Figure \ref{fig:profile} and table \ref{tab:rmse} indicate that the globally matched solutions capture the asymmetric radial distribution, including the relatively steep decline on the outer flank. The quadratic model decreases the normalized profile RMSE by approximately 27\% relative to the original Whittaker curve. Relative to the globally matched linear closure, however, the improvement is only about 10\%. The improvement attributable to the quadratic term is consequently smaller than that attributable to global matching.

A separate geometric comparison is necessary because radial normalization eliminates the absolute spatial scale and provides no direct constraint on the axial extent. The 5\%-of-peak vorticity contour defines the core and the zero-streamfunction contour defines the bubble. Each matched solution is rescaled to the digitized DNS peak-vorticity radius. Cross-sectional areas and axial extents are evaluated from the contour coordinates; all areas are expressed in units of $D^2$ and lengths in units of $D$.
\begin{figure}[!htbp]
\centering\includegraphics[width=\linewidth]{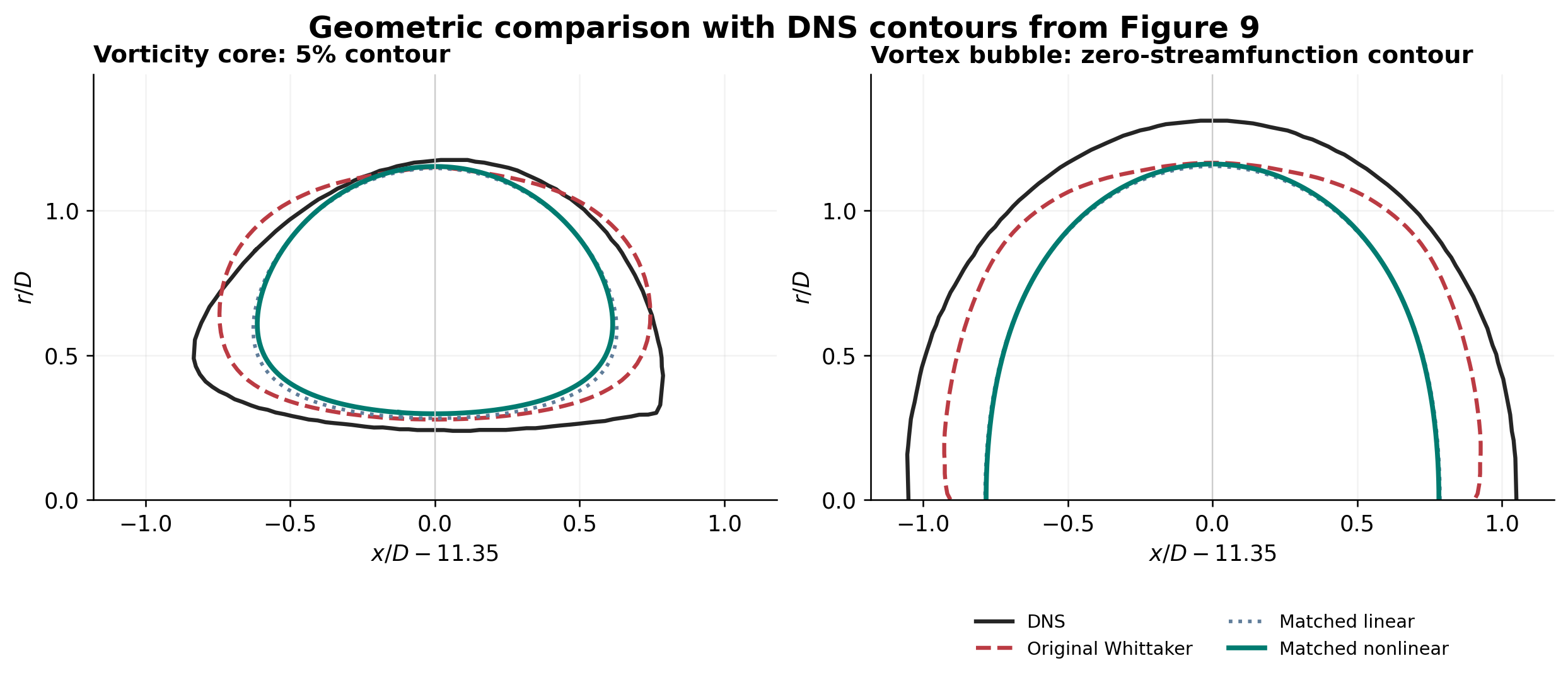}
\caption{Geometric comparison with the contours in figure 9 of \citet{wang2016}. The matched linear and quadratic models underestimate axial extent despite their favorable midplane vorticity distributions. The coordinate offset follows the original figure; area and extent comparisons are independent of this offset.}
\label{fig:geometry}
\end{figure}
\begin{table}[!htbp]
\centering\small
\caption{Digitized and predicted geometry. The core corresponds to $\omega_\theta/\omega_{\theta,\max}=0.05$.}
\label{tab:geometry}
\begin{tabular}{lrrrr}
\toprule
Quantity & DNS & Whittaker & Linear & Quadratic\\
\midrule
Core area/$D^2$ & 1.167 & 1.057 & 0.854 & 0.826\\
Bubble area/$D^2$ & 2.200 & 1.832 & 1.466 & 1.469\\
Bubble axial extent/$D$ & 2.105 & 1.853 & 1.572 & 1.565\\
Core area error (\%) & -- & $-9.4$ & $-26.8$ & $-29.2$\\
Bubble area error (\%) & -- & $-16.7$ & $-33.4$ & $-33.2$\\
\bottomrule
\end{tabular}
\end{table}

The new models underestimate core and bubble areas more severely than the original model (figure \ref{fig:geometry}; table \ref{tab:geometry}). This result is as important as the reduction in radial-profile error: a one-parameter modification of the vorticity function does not simultaneously capture the radial and axial structure of this DNS ring. A nonzero boundary intercept, a more flexible vorticity function, or a modified support threshold may provide additional geometric freedom, but these possibilities require separate calculation and validation. Global matching thus constrains the geometry and does not guarantee a reduction in all observational errors.
\FloatBarrier

\section{Compatibility of exact advective balance with viscosity}
\subsection{Nonexistence of an exactly steady isolated viscous ring}
Suppose that a regular localized vortex with $\nu>0$ is exactly steady in a translating frame and satisfies $q=f(\psi)$. Then \eqref{eq:transport} reduces to $\DD q=0$. Lifting $q$ to the rotationally symmetric five-dimensional space, regularity at the axis and decay at infinity imply by the maximum principle that $q=0$. This rules out exact stationary advective balance for a nontrivial isolated viscous ring.

A stronger argument does not require $q=f(\psi)$. In the laboratory frame, the finite kinetic energy $E=\frac12\int_{\mathbb R^3}|\bm u_{\mathrm{lab}}|^2dV_3$ obeys the unforced energy identity
\begin{equation}
 \frac{dE}{dt}=-\epsilon\int_{\mathbb R^3}|\bm\omega|^2dV_3.
 \label{eq:energy}
\end{equation}
A spatial translation of an invariant velocity field leaves $E$ unchanged. Equation \eqref{eq:energy} would thus require zero vorticity, and a finite-energy irrotational solenoidal field on the whole space is zero. This excludes all nontrivial finite-energy invariant-shape translating solutions of the unforced viscous problem. It does not exclude steady forced recirculation or slowly evolving vortex rings.

\subsection{Instantaneous compatibility with an evolving relation}
A weaker hypothesis is that an evolving viscous ring maintains $q=f(\psi,T)$ exactly for slow time $T=\epsilon t$. The local diffusion operator does not, in general, preserve such a relation. \citet{shariff2018} pointed out that the coefficients in the chain-rule expansion of $\DD f(\psi)$ vary along a closed streamline. An additional issue is that $\psi$ itself evolves as a consequence of the vorticity evolution. We account for both effects.

Consider an initial instant at which a globally matched Euler equilibrium is used as initial data for Navier--Stokes. In the frame translating at the equilibrium speed at that instant, advection is zero; therefore $q_T=\DD q$ at that instant. From \eqref{eq:lift}, $\DD(w_T+q)=0$. With regularity, decay of $q$ and $w_T\to-U_T/2$, the unique solution is
\begin{equation}
 w_T=-q-\tfrac12 U_T,\qquad
 \psi_T=-r^2q-\tfrac12 r^2U_T.
 \label{eq:instantpsi}
\end{equation}
This identity is valid distributionally for a continuous compactly supported $q$ and pointwise in the smooth interior. No assumption of a fixed streamline geometry is made. If the exact evolving vorticity relation were to persist, its instantaneous derivative would satisfy $f_T=q_T-f_\psi\psi_T$, which must be constant on each streamline. Using
\begin{equation}
 \DD f(\psi)=f_{\psi\psi}|\nabla\psi|^2+f_\psi\left(-r^2q+\frac4r\psi_r\right),
\end{equation}
we obtain the necessary compatibility condition
\begin{equation}
 \boxed{f_T=\mathcal H_U(r,x)=f_{\psi\psi}|\nabla\psi|^2
 +\frac{4}{r}f_\psi\psi_r+\frac{U_T}{2}r^2 f_\psi.}
 \label{eq:compat}
\end{equation}
If there is no scalar $U_T$ for which $\mathcal H_U$ depends only on $\psi$, exact advective balance cannot persist even instantaneously. The speed derivative in \eqref{eq:compat} is treated as a free scalar in this necessary-condition test, not as a measured physical acceleration.

\subsection{An obstruction at the axis-touching dividing streamline}
The necessary condition \eqref{eq:compat} implies an analytical obstruction for the continuous, zero-threshold vorticity functions considered here. It is independent of the numerical representation of the equilibrium.

\begin{proposition}
Let a regular Euler equilibrium have an axis-touching recirculating bubble with nested closed interior streamlines, and write $\psi=r^2w$. Suppose that $w(0,x)>0$ on an open axial interval within the bubble and is nonconstant there. Let $f\in C^2$ on the interior, with $f(0^+)=0$, $0<|f'(0^+)|<\infty$ and bounded $f''$ near zero. Then no finite scalar $U_T$ can make the instantaneous compatibility condition \eqref{eq:compat} hold on every regular interior streamline.
\end{proposition}
\begin{proof}
Select two points $x_1,x_2$ on the axial interval such that $w(0,x_1)\ne w(0,x_2)$. Regularity implies $w(r,x)=w(0,x)+O(r^2)$ near the axis. For every sufficiently small positive level $c$, the same enclosing streamline intersects each of the lines $x=x_i$ on its inner branch at
\begin{equation}
 r_i(c)=\sqrt{\frac{c}{w(0,x_i)}}\,[1+O(c)].
\end{equation}
At these points, $|\nabla\psi|^2=O(c)$, $r_i^2=O(c)$ and $\psi_r/r=2w(0,x_i)+O(c)$. Hence for any finite $U_T$,
\begin{equation}
 \lim_{c\downarrow0}\mathcal H_U(r_i(c),x_i)=8f'(0^+)w(0,x_i).
 \label{eq:axislimit}
\end{equation}
The two limits differ. If $\mathcal H_U$ were a function of $c$ alone, its values at the two intersections would agree for every sufficiently small $c$, a contradiction.
\end{proof}

For a bounded axis-touching bubble with stagnation points on the axis, $w$ vanishes at the axial endpoints and is positive at interior axial locations, so the required nonconstancy is automatic. Both closures in \eqref{eq:law} satisfy the slope hypothesis. The argument applies even if $f_T$ has no well-defined limit at the separatrix, because the contradiction compares values on the same strictly interior contour. It does not apply to detached toroidal supports or to closures with $f'(0^+)=0$. Unlike the energy argument for invariant-shape translation, this result excludes instantaneous preservation of an evolving exact vorticity relation for the specified class of initial equilibria.

\subsection{Numerical compatibility test}
For a regular contour $\psi=c$, define a period-weighted average and variance,
\begin{equation}
 \avg{a}=\frac{1}{P(c)}\oint_{\psi=c}a\frac{r}{|\nabla\psi|}\,dl,
 \quad P(c)=\oint_{\psi=c}\frac{r}{|\nabla\psi|}\,dl,
 \quad\sigma_c^2(a)=\avg{(a-\avg{a})^2}.
\end{equation}
Writing $\mathcal H_U=H_0+U_T B_0$, where $B_0=r^2f_\psi/2$, the least-squares optimal speed rate on a contour is
\begin{equation}
 U_T^{(c)}=-\frac{\operatorname{Cov}_c(H_0,B_0)}{\operatorname{Var}_c(B_0)}.
 \label{eq:localrate}
\end{equation}
A single global speed rate is found by minimizing $\sum_iP(c_i)\sigma_{c_i}^2(\mathcal H_U)$ on 17 uniformly spaced contours $c_i=0.10,0.15,\ldots,0.90$. The period weights approximate enclosed-volume weighting. The contour integrals are evaluated on the refined meridional field using polygonal contours and cubic-spline streamfunction derivatives. The normalized rate mismatch is
\begin{equation}
 \mathcal M(U_T)=\frac{1}{q_{\max}}
 \left[\frac{\sum_iP(c_i)\sigma_{c_i}^2(\mathcal H_U)}{\sum_iP(c_i)}\right]^{1/2}.
 \label{eq:mismatch}
\end{equation}
This is a rate per nondimensional diffusion time, not a percentage error in the vorticity field. Restricting the analysis to interior contours avoids the nonuniform expansion at the axis and separatrix.
\begin{figure}[!htbp]
\centering\includegraphics[width=\linewidth]{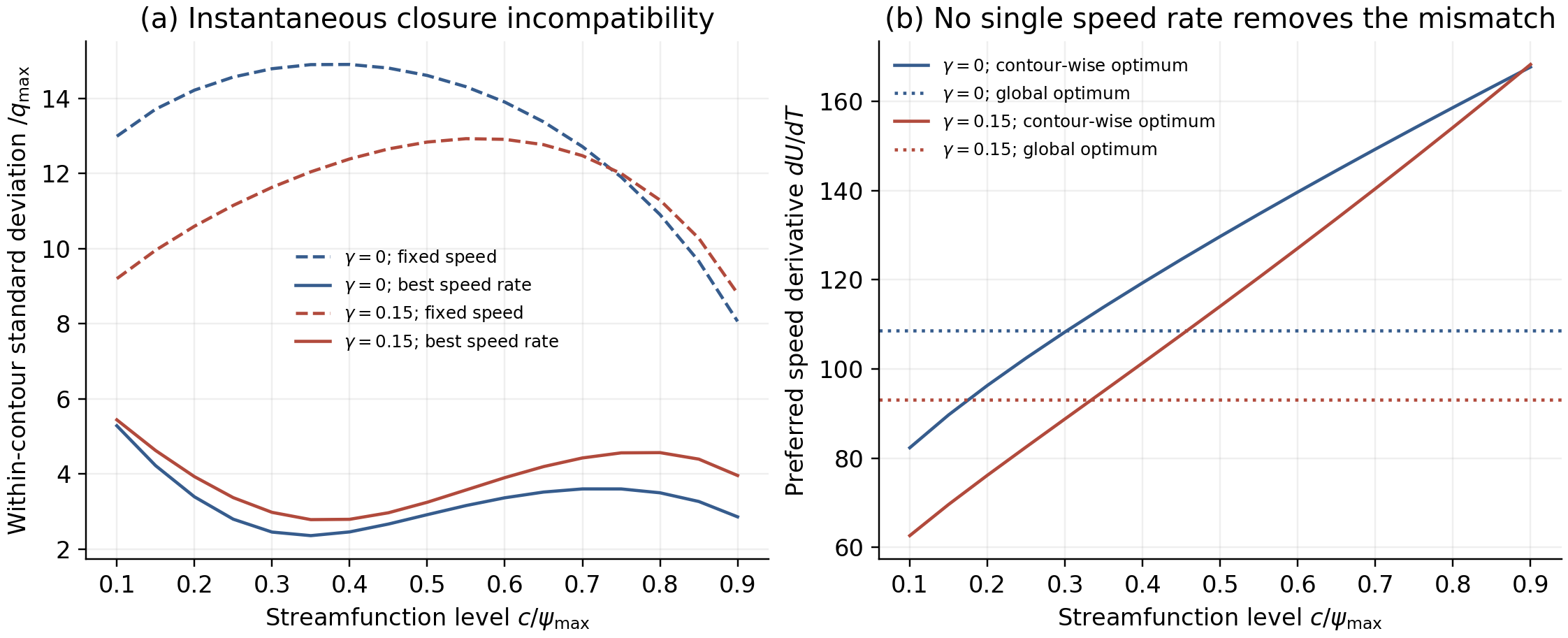}
\caption{Instantaneous departure from exact viscous compatibility for the two Euler equilibria. Left: standard deviation of the closure evolution rate on each streamline, before and after minimizing over a single speed derivative. Right: individually preferred speed derivatives compared with the global least-squares values. Neither closure admits a single speed rate that removes the mismatch.}
\label{fig:compat}
\end{figure}

\begin{table}[!htbp]
\centering\small
\caption{Instantaneous viscous diagnostics. The energy and impulse use laboratory-frame velocity and unit density. All rates are in the common nondimensional scales; the optimized $U_T$ values are diagnostic, not predicted propagation accelerations.}
\label{tab:visc}
\begin{tabular}{lrr}
\toprule
Quantity & $\gamma=0$ & $\gamma=0.15$\\
\midrule
Circulation $\Gamma$ & 12.425 & 12.008\\
Hydrodynamic impulse $I$ & 18.163 & 17.659\\
Kinetic energy $E$ & 54.844 & 52.690\\
$-E_T/E$ & 28.616 & 29.467\\
$\mathcal M(0)$ & 13.589 & 11.422\\
Best global $U_T$ & 108.578 & 93.125\\
$\min\mathcal M$ & 3.469 & 3.993\\
\bottomrule
\end{tabular}
\end{table}

The nonzero residuals in figure \ref{fig:compat} and table \ref{tab:visc} quantify the incompatibility away from the separatrix, complementing the axis-limit argument. In particular, the contour-wise optima differ substantially across the interior; allowing $U_T$ to vary does not rescue the hypothesis of exact instantaneous balance. The quadratic correction decreases the fixed-speed mismatch but does not decrease the optimized mismatch. It is therefore not appropriate to infer viscous consistency from the improvement in a single inviscid vorticity profile.

\section{Formal high-Reynolds-number viscous reduction}
\subsection{Multiple-time-scale solvability}
The failure of exact balance does not rule out a slowly evolving sequence of approximately balanced Euler cores. Motivated by the DNS of \citet{shariff2018}, we seek a formal expansion on $T=\epsilon t$ away from the separatrix and fast initial transients,
\begin{equation}
 q=q_0(r,x,T)+\epsilon q_1(r,x,T)+\cdots,\quad
 \psi=\psi_0(r,x,T)+\epsilon\psi_1(r,x,T)+\cdots.
 \label{eq:asympt}
\end{equation}
The leading order gives $q_0=f(\psi_0,T)$ and $\Dstar\psi_0=-r^2q_0$. At order $\epsilon$, using $J(\psi_1,q_0)=-f_\psi J(\psi_0,\psi_1)$, the transport equation becomes
\begin{equation}
 \frac{1}{r}J(\psi_0,g)=\DD q_0-\partial_T q_0,
 \qquad g=q_1-f_\psi\psi_1.
 \label{eq:correction}
\end{equation}
Since $r^{-1}J(\psi_0,\cdot)$ is differentiation along the leading-order trajectory, periodicity of $g$ on a closed streamline requires
\begin{equation}
 \boxed{\oint_{\psi_0=c}(\DD q_0-\partial_Tq_0)\frac{r}{|\nabla\psi_0|}\,dl=0.}
 \label{eq:solvability}
\end{equation}
This is a necessary condition for the formal quasi-steady expansion. Unlike setting advection to zero in the full viscous equation, it allows the first-order convective term to balance the nonuniform part of diffusion. The first-order equation retains the slow deformation of the streamfunction through $\partial_T q_0=f_T+f_\psi\partial_T\psi_0$. Consequently,
\begin{equation}
 f_T+f_\psi\avg{\partial_T\psi_0}=\avg{\DD f(\psi_0)}.
 \label{eq:movingpsi}
\end{equation}
The right side can be expanded as
\begin{equation}
 \avg{\DD f(\psi_0)}=f_{\psi\psi}\avg{|\nabla\psi_0|^2}
 +f_\psi\left[-f\avg{r^2}+4\avg{\psi_{0,r}/r}\right].
 \label{eq:average}
\end{equation}
This recovers the structure of the averaged diffusion operator proposed in equation (38) of \citet{shariff2018}, with the additional moving-streamfunction term on the left of \eqref{eq:movingpsi}. It is an explicit formal solvability condition, not a proof that an arbitrary viscous ring remains close to this manifold on times of order $\epsilon^{-1}$.

\subsection{Conservative enclosed-volume coordinate}
Assume nested, simple closed regular contours enclosing a single streamfunction maximum. For an interior contour $\psi_0=c$, let $\Omega_c(T)$ denote the enclosed superlevel component and define the reduced enclosed volume
\begin{equation}
 V(c,T)=\int_{\Omega_c(T)}r\,dr\,dx,\quad
 K(c,T)=\oint_{\partial\Omega_c}r|\nabla\psi_0|\,dl.
 \label{eq:volume}
\end{equation}
The physical three-dimensional volume is $2\pi V$. By the coarea formula and the motion of a regular level set,
\begin{equation}
 V_c=-P,\qquad V_T=\oint_{\psi_0=c}\frac{r\partial_T\psi_0}{|\nabla\psi_0|}\,dl
 =P\avg{\partial_T\psi_0}.
 \label{eq:coarea}
\end{equation}
The weighted integral of the diffusion term follows from
\begin{equation}
 r\DD q_0=\nabla\cdot(r\nabla q_0)+2\partial_rq_0.
\end{equation}
Since $q_0=f(c,T)$ is constant on the closed boundary, $\oint q_0 n_r\,dl=0$. With outward normal $\bm n=-\nabla\psi_0/|\nabla\psi_0|$,
\begin{equation}
 \int_{\Omega_c}r\DD q_0\,dr\,dx=-K f_c.
 \label{eq:flux}
\end{equation}
Differentiating with respect to $c$ and invoking coarea yields $P\avg{\DD q_0}=\partial_c(Kf_c)$. Thus \eqref{eq:movingpsi} is equivalent to
\begin{equation}
 P f_T+V_Tf_c=\partial_c(K f_c).
 \label{eq:vol1}
\end{equation}
Introduce $F(V,T)=f(c(V,T),T)$. Since $c_V=-1/P$ and $c_T|_V=V_T/P$, we have $f_c=-PF_V$. Equation \eqref{eq:vol1} becomes
\begin{equation}
 \boxed{\left.\frac{\partial F}{\partial T}\right|_V
 =\frac{\partial}{\partial V}\left[\mathcal D_{\mathrm{eff}}(V,T)\frac{\partial F}{\partial V}\right],
 \qquad \mathcal D_{\mathrm{eff}}(V,T)=P(V,T)K(V,T).}
 \label{eq:conservative}
\end{equation}
The geometry-dependent diffusivity is nonnegative. The volume coordinate removes the explicit slow movement of the streamfunction contours while retaining their effect through the changing coefficients $P$ and $K$. In this coordinate, the leading-order circulation interior to a closed streamline is $\int_0^V F(v,T)\,dv$. With regularity at the vortex center the flux $\mathcal D_{\mathrm{eff}} F_V$ vanishes at $V=0$, so
\begin{equation}
 \frac{d}{dT}\int_0^V F(v,T)\,dv=\mathcal D_{\mathrm{eff}}(V,T)F_V(V,T)
\end{equation}
for fixed interior $V$. This is a conservative diffusion law rather than a fixed circular-core approximation. The dependence of $P$ and $K$ on the unknown flow makes \eqref{eq:conservative} a nonlinear, nonlocal reduced evolution when coupled to \eqref{eq:poisson}.

The same formulation recovers the classical steady closed-streamline restriction. If $\partial_T q_0=0$, \eqref{eq:solvability} implies $\partial_c(K f_c)=0$. For a regular vortex center $K\to0$ as $c$ approaches the maximum, so bounded $f_c$ requires $Kf_c=0$ and hence $f_c=0$ on regular contours. Thus reduced vorticity is uniform within the steady closed-streamline region, consistent with the axisymmetric form of the Prandtl--Batchelor result \citep{batchelor1956}.

\subsection{First-order non-advectively-balanced correction}
Let $\bm X_c(a)$ be a leading-order trajectory on a closed streamline parametrized by the advective travel time $a$, with period $P(c,T)$. Equation \eqref{eq:correction} may be integrated explicitly:
\begin{equation}
 g(\bm X_c(a),T)=g_c(T)+\int_0^a
 \left[\DD q_0-\partial_Tq_0\right](\bm X_c(b),T)\,db.
 \label{eq:g}
\end{equation}
Condition \eqref{eq:solvability} makes this solution periodic. The arbitrary constant $g_c$ is fixed by a normalization, for example by assigning the contour mean of $g$ to zero and absorbing the mean correction into the leading-order closure. The streamfunction correction must then satisfy
\begin{equation}
 (\Dstar+r^2 f_\psi)\psi_1=-r^2g
 \label{eq:psi1}
\end{equation}
within the core, together with the appropriate exterior matching conditions, far-field speed correction and normalization. Equation \eqref{eq:g} is the analytical expression for the leading-order departure from advective balance. Solving \eqref{eq:psi1} globally and controlling its magnitude are required to determine the actual first-order velocity and vorticity fields.

\subsection{Global constraints and the dividing streamline}
The finite-viscosity problem cannot be closed by maintaining a compact vorticity support at every time. Vorticity diffuses across the dividing streamline into an edge layer and wake. For the positive initial vorticity considered here, the parabolic equation in the lifted space precludes a sharply compact support for positive time. In addition, advective periods become large near separatrix stagnation points, where the formal periodic averaging is nonuniform. An edge-layer matching condition on the outermost admissible volume contour is therefore required. A Robin-type flux law motivated by \citet{shariff2018} is one possible modeling choice; its coefficient cannot be obtained from the interior solvability analysis alone.

An additional local result follows from the initially continuous vorticity law. Consider a regular point of the dividing streamline away from the axis and stagnation points, and let $n$ be signed distance measured into the bubble. Initially,
\begin{equation}
 q(n,0)=a n_++O(n_+^2),\qquad a=f'(0^+)|\nabla\psi_0|.
\end{equation}
In the limit $t\downarrow0$ at fixed positive viscosity, normal diffusion dominates the leading inner expansion at $n=O(\sqrt{T})$; curvature, tangential advection, and the finite displacement of the dividing streamline enter at higher order. The local heat equation with this initial ramp has the similarity solution
\begin{equation}
 q(n,T)\sim a\left[\frac{n}{2}\operatorname{erfc}\!\left(-\frac{n}{2\sqrt T}\right)
 +\sqrt{\frac{T}{\pi}}\exp\!\left(-\frac{n^2}{4T}\right)\right].
 \label{eq:edgeheat}
\end{equation}
In particular,
\begin{equation}
 q(0,T)\sim a\sqrt{T/\pi},\qquad
 \partial_n q(0,T)\sim\tfrac12 a,\qquad
 \int_{-\infty}^0q(n,T)\,dn\sim\tfrac12 aT.
 \label{eq:edgeflux}
\end{equation}
The initially zero intercept therefore becomes nonzero at a rate that depends on the local normal streamfunction gradient. Since $a$ generally varies along the dividing streamline, the initially generated edge vorticity need not be uniform. The factor of one-half in the initial diffusive flux reflects smoothing of the jump in the normal derivative, rather than a discontinuity in the vorticity itself. This short-time result is local and does not describe the later advection and accumulation of vorticity in the wake. In particular, the limits of vanishing viscosity at fixed slow time and vanishing time at fixed viscosity must not be interchanged.

The streamfunction must be recalculated from the global vorticity distribution, including any exterior vorticity needed to describe the wake. On the slow time scale the instantaneous Euler core could be obtained by solving the global potential problem with the current $F(V,T)$, with the translation speed and scaling constrained by impulse conservation and the chosen position convention. At finite viscosity a prescription of the edge flux and the outer vorticity is necessary to complete this algorithm. If the outer volume boundary $V_b(T)$ moves, the circulation budget inside it contains both diffusive flux and the moving-boundary term:
\begin{equation}
 \frac{d}{dT}\int_0^{V_b(T)} F\,dV
 =\left[\mathcal D_{\mathrm{eff}} F_V\right]_{V_b}+F(V_b,T)V_b'(T).
\end{equation}
This expression is formal when $V_b$ approaches the true separatrix; matching should supply the limiting flux.

Useful global diagnostics for an isolated decaying axisymmetric flow are the circulation, hydrodynamic impulse and laboratory-frame energy (per unit density),
\begin{equation}
 \Gamma=\int q r\,dr\,dx,\quad
 I=\pi\int r^3 q\,dr\,dx,\quad
 E=\pi\int\psi_{\mathrm{lab}} q r\,dr\,dx.
 \label{eq:integrals}
\end{equation}
Under suitable decay and axis regularity, the full Navier--Stokes equations imply
\begin{equation}
 \Gamma_T=-2\int_{-\infty}^{\infty}q(0,x,T)\,dx,
 \qquad I_T=0,\qquad E_T=-2\pi\int r^3 q^2\,dr\,dx.
 \label{eq:budgets}
\end{equation}
The circulation identity follows by integrating \eqref{eq:transport} with weight $r$, leaving the axis diffusion flux. Impulse conservation follows from the divergence form of $\DD$ with weight $r^3$ and the self-adjoint streamfunction equation for the advective term. The energy identity is \eqref{eq:energy} in slow time. The streamfunction used for energy must be the laboratory-frame function: using the translating-frame $\psi$ in \eqref{eq:integrals} alone omits $UI/2$. These constraints distinguish core circulation loss from changes in the total circulation and supply global checks on the viscous evolution.

\section{Short-time evolution of a balanced vortex}
\label{sec:shorttime}
The interior law \eqref{eq:conservative} is an asymptotic equation for a slowly changing balanced core. A necessary initial-time test follows directly from the instantaneous evolution of an Euler equilibrium. At fixed enclosed volume, the period-weighted contour mean $\overline q(V,t)$ has initial slow-time derivative
\begin{equation}
 \left.\partial_T\overline q\right|_{V,t=0}=\avg{\DD q_0}=P^{-1}\partial_c(K f_c).
 \label{eq:initialtendency}
\end{equation}
Indeed, at $t=0$ the reduced vorticity is constant on the contour. Variations of the period weights therefore cancel in differentiation of the normalized mean. The remaining geometric contribution is $f_c(c_T|_V-\avg{\psi_T})$, which vanishes by \eqref{eq:coarea}. Equation \eqref{eq:initialtendency} is an exact initial tendency on regular interior contours; extrapolating it to finite time tests the persistence of the initial averaged response, not the accuracy of an independently integrated slow-time model.

\subsection{Independent time discretization}
The quadratic equilibrium ($\gamma=0.15$) is recomputed on uniform meridional meshes in $0\leq r\leq2.4$, $|x|\leq2.4$ with spacings $h=0.04$, $0.025$ and $0.02$. The equation $\DD w_{\mathrm{lab}}=-q$ is solved using second-order finite differences and the regular axis limit $\DD w_{\mathrm{lab}}=4w_{\mathrm{lab},rr}+w_{\mathrm{lab},xx}$ at $r=0$. At the remaining boundaries, the potential is obtained from the multipole moments of the instantaneous source, retaining Gegenbauer degrees $0\leq\ell\leq12$, including odd degrees. The initial discrete equilibrium is normalized as in section 4; on the finest grid $A=62.7242$ and $U=3.37047$, compared with the spectral values in table \ref{tab:params}. The translation speed of the coordinate system is held fixed at its initial value; no constraint is imposed on the motion of the vortex relative to that frame. Vorticity is set to zero on the remote boundaries. The transport equation is advanced by a third-order strong-stability-preserving Runge--Kutta method with $\Delta t\leq0.03h$, centered diffusion and upwind face fluxes using monotonized-central reconstruction with the advective-form divergence correction. The simulation remains nonnegative to the reported precision. The method is distinct from the spectral integral discretization of the Euler equilibria.

The two viscous cases use $\epsilon=0.002$ and $0.004$ ($Re=500$ and $250$ based on the fixed scales $U_*$ and $L$). An inviscid control ($\epsilon=0$) is integrated with each mesh to quantify numerical drift of the equilibrium. Results are sampled at $t=0.025$, $0.05$, $0.10$ and $0.20$. The initial streamline levels $c_0=0.20,0.35,0.50,0.65,0.80$ define five enclosed volumes. At subsequent times, spline-refined contour intersections on 360 rays and period-weighted quadrature are used to recover the mean $\overline q$ on the corresponding fixed volumes. The finite-time tendency attributable to viscosity is estimated by subtracting the inviscid control:
\begin{equation}
 R_{\epsilon}(V,t)=\frac{\overline q_{\epsilon}(V,t)-\overline q_{0}(V,t)}{\epsilon t}.
 \label{eq:finite_tendency}
\end{equation}
Here the subscript zero on the second mean denotes the time-evolved numerical inviscid control, rather than the initial profile. This difference reduces the leading numerical drift but cannot remove all discretization effects, including the interaction of numerical and physical diffusion. Relative tendency errors are computed as the Euclidean norm of the difference between \eqref{eq:finite_tendency} and \eqref{eq:initialtendency}, divided by the norm of the latter, on the selected contours.

\begin{figure}[!htbp]
\centering\includegraphics[width=\linewidth]{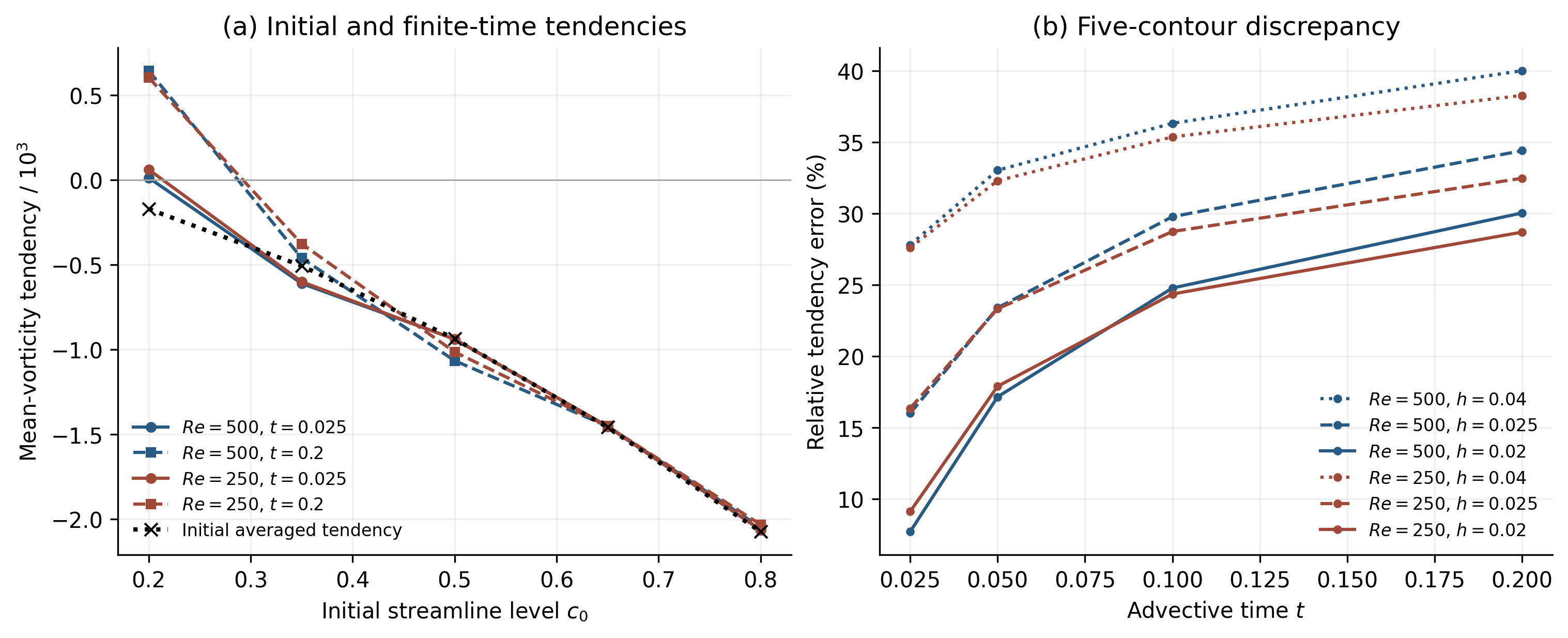}
\caption{Short-time evolution of the quadratic Euler equilibrium. (a) Finite-time, inviscid-control-subtracted tendencies at fixed enclosed volumes on the finest mesh, compared with the initial analytical tendency. (b) Relative discrepancy over all five volumes, for three mesh spacings and two Reynolds numbers. The tendency is not a pointwise vorticity error.}
\label{fig:shorttime}
\end{figure}

\begin{table}[!htbp]
\centering\small
\caption{Relative discrepancy (\%) between the initial analytical tendency and the finite-time response on the finest mesh ($h=0.02$). The inner subset excludes the outermost sampled contour ($c_0=0.20$).}
\label{tab:shorttime}
\begin{tabular}{crrrr}
\toprule
&\multicolumn{2}{c}{$Re=500$}&\multicolumn{2}{c}{$Re=250$}\\
\cmidrule(lr){2-3}\cmidrule(lr){4-5}
$t$ & All & Inner & All & Inner\\
\midrule
0.025 & 7.7 & 3.8 & 9.1 & 3.4\\
0.050 & 17.2 & 5.3 & 17.9 & 3.8\\
0.100 & 24.8 & 4.3 & 24.4 & 2.9\\
0.200 & 30.0 & 5.1 & 28.7 & 5.7\\
\bottomrule
\end{tabular}
\end{table}

\subsection{Interior response and global budgets}
Figure \ref{fig:shorttime} and table \ref{tab:shorttime} show that the inner four volumes retain tendencies close to the initial averaged prediction over the interval considered. On the finest mesh, the relative discrepancy over these four contours is 2.9--5.7\%, whereas the five-contour discrepancy grows to approximately 29--30\% by $t=0.20$. At the outermost sampled volume the initial tendency is weakly negative, but the finite-time response becomes positive; the discrepancy is also sensitive to the grid spacing. This behavior illustrates the greater sensitivity of the peripheral flow to diffusion, advective adjustment and numerical transport. In particular, the early-time five-contour discrepancy decreases from about 28\% on the coarsest mesh to 8--9\% on the finest mesh. The largest discrepancy therefore cannot be attributed uniquely to a physical failure of the averaged law. The results demonstrate agreement with the initial inner-core tendency but do not establish convergence of a coupled slow-time solution near the separatrix.

The global budgets provide independent diagnostics. For the finest mesh, the uncorrected relative impulse drift by $t=0.20$ is 0.119\% in the inviscid control and 0.082\% and 0.060\% in the two viscous cases. The corresponding energy decreases are 0.034\%, 1.19\% and 2.31\%. From the initial dissipation, $-E_T/E=29.46$, the predicted linear-in-time viscous energy decreases at $t=0.20$ are 1.18\% and 2.36\%, respectively. These comparisons support the energy-dissipation scaling over the short interval. The finest-grid within-contour standard deviation of $q$ at $t=0.20$ remains below 1\% of the initial peak reduced vorticity for both viscous cases. This small scatter is compatible with approximate advective balance despite the analytical obstruction to exact balance. The interval is shorter than the initial turnover period on most of the sampled contours; it does not test long-time advection, the edge-layer flux law or the evolution over a full diffusion time.
\FloatBarrier

\section{Discussion}
The global equilibrium formulation and the viscous analysis address different aspects of the vortex-ring problem. In the Euler limit, the exact cancellation of nonlinear transport allows the core structure to be determined from a prescribed vorticity function without imposing a shape on the dividing streamline. The global integral representation incorporates the induced exterior velocity as part of the same solution. The zero-threshold closures considered here reproduce the radial asymmetry of post-formation rings but constrain the axial structure too strongly. This discrepancy indicates that fitting the midplane profile alone is insufficient to identify a global equilibrium. In particular, the nonzero intercept reported for viscous rings by \citet{shariff2018} and a more flexible vorticity function are physically relevant alternatives to the zero-intercept family. The inverse reconstruction framework of \citet{danaila2015} offers a systematic approach for comparing such functions against spatially distributed observations.

The compatibility condition shows why the vorticity function cannot simply be made time-dependent in the steady Euler solution. The streamfunction changes as vorticity diffuses; its instantaneous response cancels part of the chain-rule diffusion term but leaves a spatially nonuniform residual. For the axis-touching equilibria, this residual cannot be removed by any initial acceleration of the translating frame. At high Reynolds number, approximate balance is nevertheless possible: the first-order convective correction compensates for the nonuniform diffusion that cannot be represented by a changing vorticity function alone. The conservative interior law expresses the corresponding period-averaged evolution in a coordinate independent of the arbitrary instantaneous labeling of streamlines. It extends the averaged operator of \citet{shariff2018} by retaining the slow deformation of the contours.

At the dividing streamline, the local similarity solution predicts a nonzero intercept generated by diffusion from an initially continuous but non-differentiable vorticity field. This mechanism is distinct from the finite-time edge-layer transport analyzed by \citet{shariff2018}. The near-edge period and the topology of the open streamlines preclude a uniform extension of the interior equation to the separatrix. Thus a global description over diffusive time scales requires both the leading-order core evolution and an exterior vorticity transport problem. The finite-time calculations in section \ref{sec:shorttime} examine the initial interior response rather than establishing a slow-manifold approximation for times of order $Re$. The thin-filament vanishing-viscosity theory of \citet{gallay2024} concerns a different limit and does not justify a finite-thickness expansion near the separatrix.

\section{Conclusions}
A global nonlinear integral representation of the swirl-free axisymmetric Euler equations has been constructed using the five-dimensional Newtonian potential. The Gegenbauer expansion determines the rotational and exterior flows jointly, with the translation speed and free boundary obtained as part of the equilibrium. Linear and quadratic continuous-vorticity closures yield asymmetric radial distributions. The quadratic closure reduces the normalized radial-profile error relative to the Fourier--Whittaker reference, while both matched closures underestimate the observed bubble area and axial extent.

For viscous evolution, the laboratory-frame energy identity rules out a nontrivial isolated vortex translating with invariant shape. A stronger, local compatibility result establishes that an initially balanced axis-touching Euler vortex with $f'(0^+)\ne0$ cannot preserve an exact evolving vorticity--streamfunction relation, even if its propagation speed changes. This obstruction motivates a formal high-Reynolds-number theory in which the leading-order core remains balanced while a periodic first-order correction accommodates the nonuniform component of diffusion. The resulting conservative interior diffusion equation has geometry-dependent diffusivity $PK$, expressed entirely in terms of the instantaneous streamline period and normal streamfunction gradient. The initial edge-layer solution independently predicts the emergence of nonzero reduced vorticity at the dividing streamline. Time-dependent computations at two Reynolds numbers recover the initial averaged tendency to within 2.9--5.7\% on the inner four sampled contours of the finest mesh, while the outermost contour exhibits a substantially larger, mesh-sensitive discrepancy. These results establish the mathematical distinction between exact Euler balance and its viscous, streamline-averaged counterpart.

\appendix
\section{Interior series and perturbation of the equilibrium branch}
A complementary representation for a polynomial closure $f(\psi)=B+A\psi+C\psi^2$ is available in the rotational region. Let $y=r^2$ and expand the midplane-symmetric solution as $\psi=\sum_{n\geq0}a_n(y)x^{2n}$. The transformed equation $4y\psi_{yy}+\psi_{xx}+yf(\psi)=0$ yields the recurrence
\begin{equation}
 a_{n+1}=-\frac{y}{(2n+2)(2n+1)}\left[4a_n''+Aa_n+C\sum_{k=0}^n a_k a_{n-k}+B\delta_{n0}\right].
 \label{eq:recurrence}
\end{equation}
For analytic initial data $a_0(y)$, the Cauchy--Kowalevski theorem supplies a local analytic solution about $x=0$; $a_0(0)=0$ enforces the axis condition for analytic coefficients. The recurrence permits genuinely nonlinear polynomial closures without Fourier transformation. Its global convergence and the determination of $a_0$ by exterior matching are separate issues. It is not used as a standalone global solution in the following computations.

One may also perturb the globally matched linear closure rather than perturbing Hill's discontinuous profile. Let $\psi=\psi_0+\gamma\phi+O(\gamma^2)$ and $A=A_0+\gamma A_1+O(\gamma^2)$. For a differentiable equilibrium branch, the first-order equation away from the degenerate axis and stagnation points is
\begin{equation}
 (\Dstar+A_0 r^2 H(\psi_0))\phi
 =-r^2\left[A_1(\psi_0)_++A_0(\psi_0)_+^2\right].
 \label{eq:branch}
\end{equation}
The far-field perturbation is $\phi\sim-U_1r^2/2$. On a regular part of the dividing streamline, the outward normal displacement is $h=\phi/|\nabla\psi_0|$. Equation \eqref{eq:branch} gives an analytical starting point for higher-order continuation, conditional upon invertibility of the normalized linearized free-boundary problem. The expansion is conditional on the regularity of the normalized equilibrium branch.


\begin{thebibliography}{20}
\bibitem[Atanasiu et al.(2004)]{atanasiu2004} Atanasiu, C. V., G\"unter, S., Lackner, K. \& Miron, I. G. 2004 Analytical solutions to the Grad--Shafranov equation. \emph{Phys. Plasmas} \textbf{11}, 3510.
\bibitem[Batchelor(1956)]{batchelor1956} Batchelor, G. K. 1956 On steady laminar flow with closed streamlines at large Reynolds number. \emph{J. Fluid Mech.} \textbf{1}, 177--190. \href{https://doi.org/10.1017/S0022112056000123}{doi:10.1017/S0022112056000123}.
\bibitem[Danaila \& H\'elie(2008)]{danaila2008} Danaila, I. \& H\'elie, J. 2008 Numerical simulation of the postformation evolution of a laminar vortex ring. \emph{Phys. Fluids} \textbf{20}, 073602.
\bibitem[Danaila \& Protas(2015)]{danaila2015} Danaila, I. \& Protas, B. 2015 Optimal reconstruction of inviscid vortices. \emph{Proc. R. Soc. A} \textbf{471}, 20150323. \href{https://doi.org/10.1098/rspa.2015.0323}{doi:10.1098/rspa.2015.0323}.
\bibitem[Fukumoto \& Moffatt(2000)]{fukumoto2000} Fukumoto, Y. \& Moffatt, H. K. 2000 Motion and expansion of a viscous vortex ring. Part 1. A higher-order asymptotic formula for the velocity. \emph{J. Fluid Mech.} \textbf{417}, 1--45. \href{https://doi.org/10.1017/S0022112000008995}{doi:10.1017/S0022112000008995}.
\bibitem[Fukumoto \& Kaplanski(2008)]{fukumoto2008} Fukumoto, Y. \& Kaplanski, F. 2008 Global time evolution of an axisymmetric vortex ring at low Reynolds numbers. \emph{Phys. Fluids} \textbf{20}, 053103.
\bibitem[Gallay \& \v{S}ver\'ak(2024)]{gallay2024} Gallay, T. \& \v{S}ver\'ak, V. 2024 Vanishing viscosity limit for axisymmetric vortex rings. \emph{Invent. Math.} \textbf{237}, 275--348. \href{https://doi.org/10.1007/s00222-024-01261-5}{doi:10.1007/s00222-024-01261-5}.
\bibitem[Hill(1894)]{hill1894} Hill, M. J. M. 1894 On a spherical vortex. \emph{Phil. Trans. R. Soc. Lond. A} \textbf{185}, 213--245.
\bibitem[Kaplanski et al.(2012)]{kaplanski2012} Kaplanski, F., Fukumoto, Y. \& Rudi, Y. 2012 Reynolds-number effect on vortex ring evolution in a viscous fluid. \emph{Phys. Fluids} \textbf{24}, 033101.
\bibitem[Norbury(1973)]{norbury1973} Norbury, J. 1973 A family of steady vortex rings. \emph{J. Fluid Mech.} \textbf{57}, 417--431.
\bibitem[Radu \& Stevenson(2026)]{radu2026} Radu, R.-O. \& Stevenson, N. 2026 Smooth and swirling steady vortex rings near the Hill--Norbury family. Preprint, \href{https://arxiv.org/abs/2609.22513}{arXiv:2609.22513}.
\bibitem[Rhines \& Young(1983)]{rhines1983} Rhines, P. B. \& Young, W. R. 1983 How rapidly is a passive scalar mixed within closed streamlines? \emph{J. Fluid Mech.} \textbf{133}, 133--145.
\bibitem[Shariff \& Krueger(2018)]{shariff2018} Shariff, K. \& Krueger, P. S. 2018 Advective balance in pipe-formed vortex rings. \emph{J. Fluid Mech.} \textbf{836}, 773--796. \href{https://doi.org/10.1017/jfm.2017.814}{doi:10.1017/jfm.2017.814}.
\bibitem[Wang(2016)]{wang2016} Wang, R.-Q. 2016 An axisymmetric steady state vortex ring model. Preprint, \href{https://arxiv.org/abs/1601.06414}{arXiv:1601.06414}.
\bibitem[Zhang \& Danaila(2013)]{zhang2013} Zhang, Y. \& Danaila, I. 2013 Existence and numerical modelling of vortex rings with elliptic boundaries. \emph{Appl. Math. Model.} \textbf{37}, 4809--4824. \href{https://doi.org/10.1016/j.apm.2012.10.013}{doi:10.1016/j.apm.2012.10.013}.
\end{thebibliography}
\end{document}